\documentclass[twocolumn]{aastex63}
\usepackage{amsmath,amssymb}
\usepackage{graphicx}
\usepackage{booktabs}
\usepackage{lineno}

\shorttitle{Phase reversal in the coronal brightness--field relation}
\shortauthors{Chen et al.}

\begin{document}

\title{A phase reversal in the coronal brightness--magnetic field relation:\\
topological confinement and the steady solar corona}

\author{W. Q. Chen}
\affiliation{Yunnan Observatories, Chinese Academy of Sciences, Kunming 650011, China}
\affiliation{University of Chinese Academy of Sciences, Beijing 100049, China}
\affiliation{Yunnan Key Laboratory of Solar Physics and Space Science, Kunming 650216, China}
\affiliation{State Key Laboratory of Space Weather, Chinese Academy of Sciences, Beijing 100190, China}

\author{K. J. Li}
\affiliation{Yunnan Observatories, Chinese Academy of Sciences, Kunming 650011, China}
\affiliation{Yunnan Key Laboratory of Solar Physics and Space Science, Kunming 650216, China}
\affiliation{State Key Laboratory of Space Weather, Chinese Academy of Sciences, Beijing 100190, China}

\author{J. C. Xu}
\affiliation{Yunnan Observatories, Chinese Academy of Sciences, Kunming 650011, China}

\begin{abstract}
The solar corona is often discussed in terms of a flux--luminosity relation in which brighter emission accompanies stronger magnetic flux when averaged over active regions \citep{Fisher1998}. Here we report a complementary observational signature from 14 years of synoptic 171 \AA\ imaging from the Solar Dynamics Observatory: the correlation between coronal intensity and the solar cycle reverses sign across a well-defined intensity threshold, being negative for the weaker emission and positive for the stronger emission, and this reversal occurs at both low and high latitudes. The same structure is obtained from the daily total intensity and from the daily number of data points. We interpret this phase reversal as evidence that closed magnetic topology provides the long-lived confinement that allows locally injected energy to accumulate into a steady corona, while open fields channel energy into the solar wind. This reframes the coronal heating problem from local energy conversion to global energy confinement, and 
provides a solar-scale constraint on the stellar wind–activity relation.
\end{abstract}


\section{Introduction}

The solar corona is two orders of magnitude hotter than the photosphere, and it remains so over solar cycles. The standard explanation is that magnetic energy, generated by the dynamo and released through wave dissipation or reconnection, heats the coronal plasma \citep{Parker1988,Heyvaerts1983,Cranmer2009,Klimchuk2006}. This framework addresses how energy is converted into heat, and how impulsive heating on unresolved strands can maintain coronal temperatures beyond the cooling time of individual loops \citep{Klimchuk2006}. What it does not address in a global, topological way is why the heated plasma remains confined: if energy escapes as fast as it is deposited, no steady corona can exist \citep{DeMoortel2015,Viall2017}.

The escape problem is not trivial. Under typical coronal conditions, the thermal conductivity along magnetic field lines is roughly thirteen orders of magnitude larger than the cross-field conductivity \citep{Spitzer1962}. In an open field, energy can therefore escape along the field on timescales far shorter than the heating timescale. A steady corona requires that the deposited energy be confined long enough. The question is what provides this confinement.

The answer, we argue, is magnetic topology. In a closed field, cross-field transport is severely suppressed, and there is no open channel along which energy can escape \citep{Parker1988,Cranmer2009}. Energy must be dissipated locally and radiated away. In an open field, energy escapes freely along the field and is converted into bulk outflow. The distinction is not one of residence time, but of whether an escape channel exists at all.

This topological distinction predicts a specific observational signature: if confinement controls coronal brightness, then the brightness--field relation should differ between regions dominated by closed and open fields. We test this prediction using synoptic 171 \AA\ imaging and full-disk magnetograms.

\section{Results}

\subsection{Observed phase relations}

We analysed 171\,\AA\ synoptic maps from AIA/SDO \citep{Lemen2012}
covering Carrington rotations 2097--2280 (2010 May 20 to 2024 February
14). Two datasets are used throughout. Data~I is the full calibrated
series (CRs 2097--2280). Data~II is the post-calibration segment
(2012.47--2024.02), which was left unchanged by the calibration
procedure and therefore serves as a consistency check. The calibrated
synoptic maps are shown in Figure~\ref{fig:synoptic}. After calibration
(see Appendix), we divided the data into low ($0$--$55^\circ$) and high
($>55^\circ$) latitudes following \citet{Yang2024}.

\begin{figure*}[t]
	\centering
	\includegraphics[width=\textwidth]{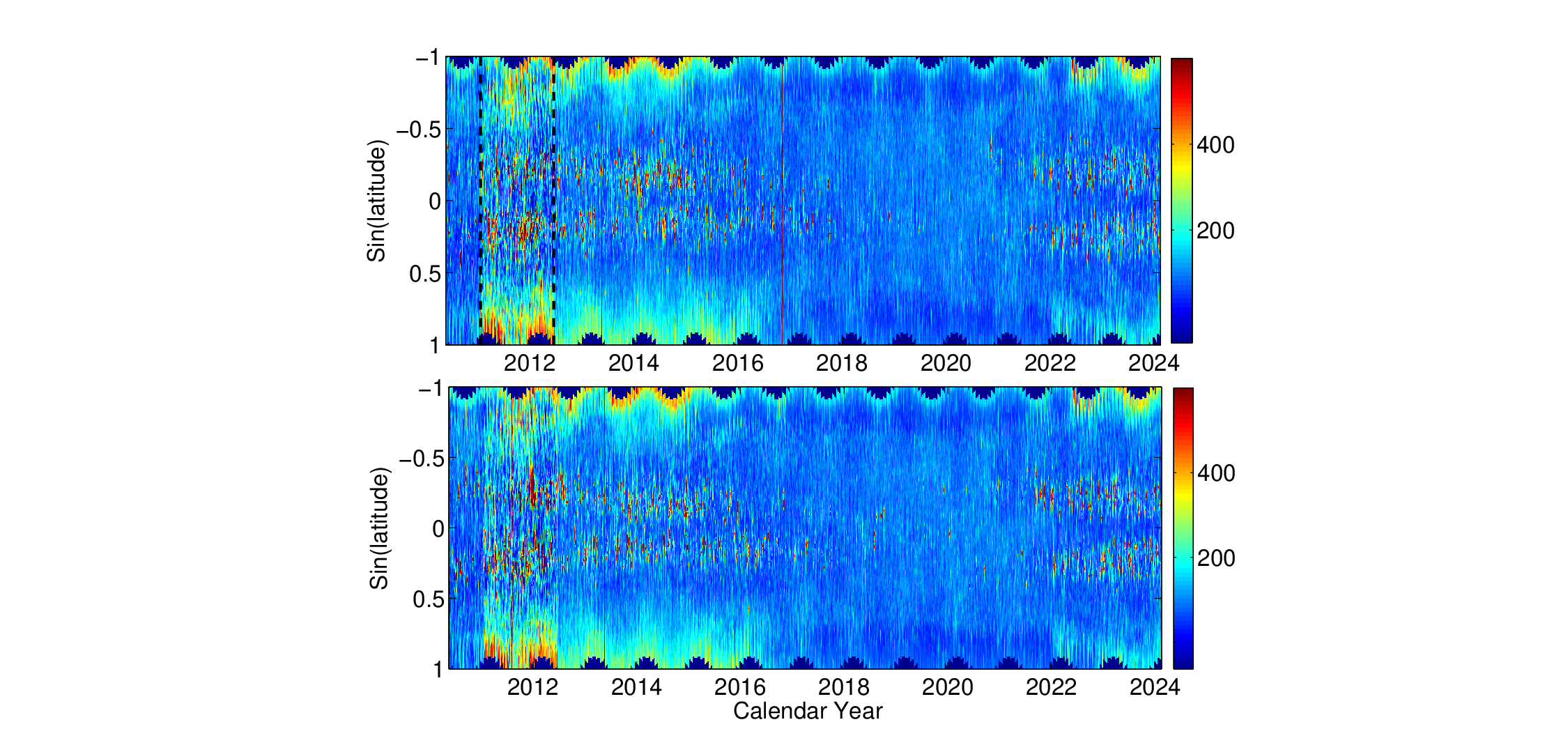}
	\caption{Synoptic maps of the 171\,\AA\ corona from CRs 2097 to 2280. Top: original maps. Bottom: after calibration. The intensity between the two vertical dashed lines (2011.05--2012.47) is noticeably higher. The butterfly pattern of high-intensity regions matches the latitudinal distribution of active and ephemeral regions, while the weaker, more uniform emission traces the quiet-Sun network that dominates the anti-phase component.}
	\label{fig:synoptic}
\end{figure*}

\begin{figure*}[t]
	\centering
	\includegraphics[width=\textwidth]{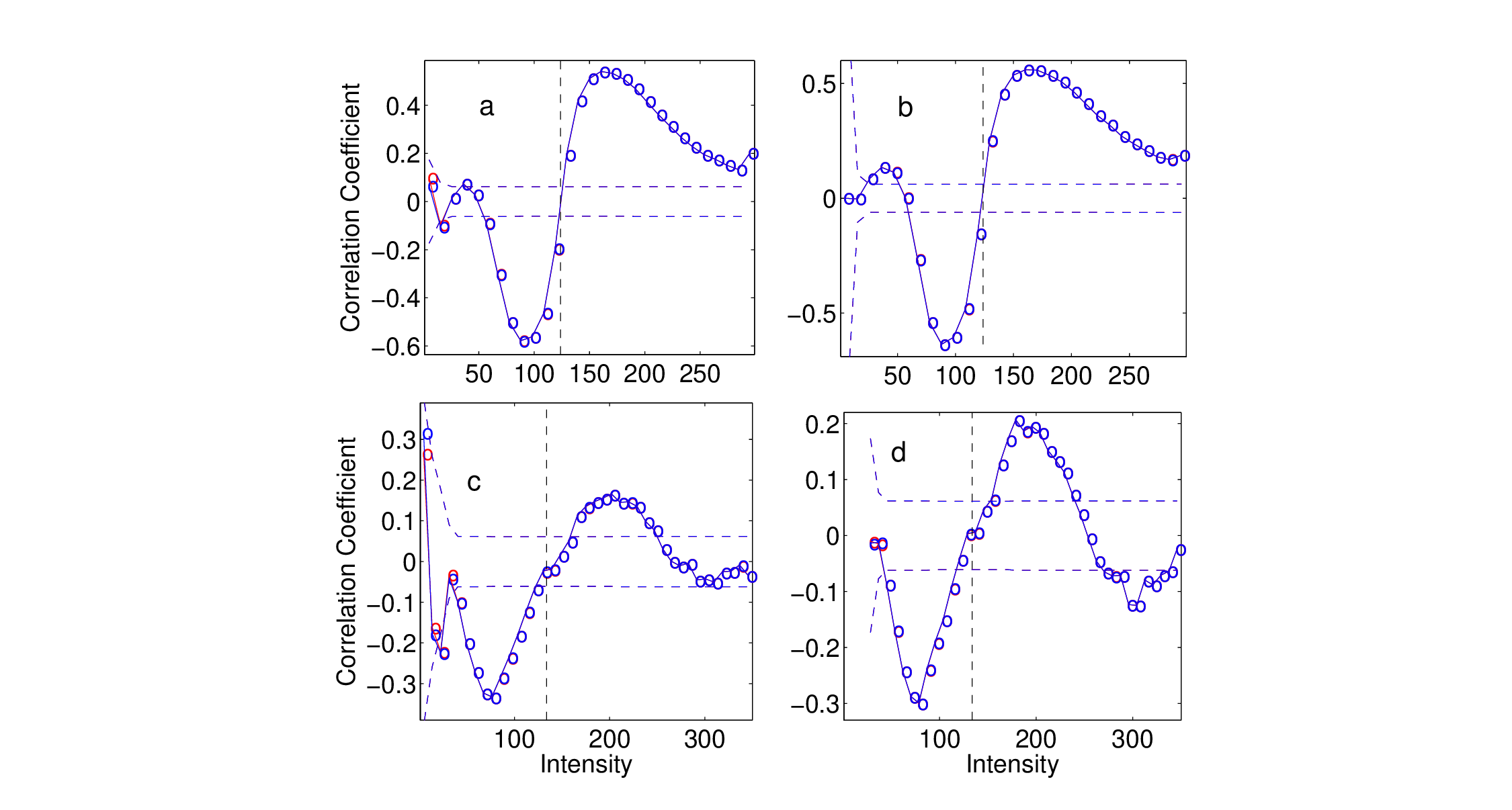}
	\caption{Solar-cycle correlation of coronal intensity.
		(a) Low latitudes (0--55$^\circ$), Data~I.
		(b) Low latitudes, Data~II.
		(c) High latitudes ($>55^\circ$), Data~I.
		(d) High latitudes, Data~II.
		Blue circles: Pearson correlation coefficient between the daily total 171\,\AA\ intensity in each intensity bin and the daily sunspot number.
		Red circles: the same but for the daily number of data points in each bin.
		Horizontal dashed lines: 95\% confidence levels.
		The vertical dashed lines define Components I and II.}
	\label{fig:corr}
\end{figure*}

For each latitude band, we divided the intensity range into bins---30
equal bins over 0--300 DN at low latitudes, 40 equal bins over 0--350 DN
at high latitudes---and formed two daily time series per bin: the total
intensity in that bin and the number of data points in that bin. For
each daily series we computed the Pearson correlation coefficient
($r_{\rm SSN}$) with the daily sunspot number (version 2, SILSO). The
resulting bin-by-bin coefficients are shown in Figure~\ref{fig:corr}:
blue circles refer to the daily total intensity, red circles to the
daily number of data points. The salient feature is the sign change of
the blue and red curves along the intensity axis, which locates the
threshold at each latitude.

The threshold is the intensity at which the correlation coefficient
crosses zero, obtained by linear interpolation between adjacent bins.
The crossing arises because the low-intensity bins are dominated by the
anti-phase component, while the high-intensity bins are dominated by
the in-phase component; as the intensity range of a bin increases, the
in-phase contribution overtakes the anti-phase one, and the correlation
passes through zero. The threshold therefore marks the intensity at
which the two contributions balance, rather than being imposed a priori.
The resulting phase structure is summarised in Table~\ref{tab:components}.
At both latitudes the correlation changes sign at a well-defined
threshold: $\approx 123.8$ DN at low latitudes and $\approx 133.7$ DN at
high latitudes. Intensities below the threshold (Component~I) vary in
anti-phase with the solar cycle; intensities above it (Component~II)
vary in phase. The fraction of data points listed in
Table~\ref{tab:components} is the number of daily measurements falling
within each intensity range, divided by the total number of measurements
at that latitude. The correlation coefficients with the sunspot number
are $-0.56$ and $+0.52$ at low latitudes, and $-0.59$ and $+0.65$ at
high latitudes; these are computed over the full component, whereas
Figure~\ref{fig:corr} plots the coefficient for each individual
intensity bin, so the two are not expected to coincide at the extreme
bins. The same phase structure is obtained for Data~II
(Table~\ref{tab:A1}), and the result is unchanged whether we use the
total daily intensity or the daily number of data points. The
two-component structure is therefore not an artefact of the calibration
or of uneven sampling.

The key observational result is the sign reversal across the intensity
threshold: weaker emission varies in anti-phase with the solar cycle,
while stronger emission varies in phase, at both low and high latitudes
(Table~\ref{tab:components} and Figure~\ref{fig:corr}). The phase
structure is therefore not a latitude-dependent effect but a property
of the two intensity components.

\begin{table}[t]
	\centering
	\caption{Phase structure (Data~I). The correlation coefficient is computed over the full component and refers to the daily total intensity versus the daily sunspot number. Component~I (below threshold) is anti-phase; Component~II (above threshold) is in-phase.}
	\label{tab:components}
	\footnotesize
	\begin{tabular}{lcccc}
		\toprule
		& \multicolumn{2}{c}{Low} & \multicolumn{2}{c}{High} \\
		\cmidrule(lr){2-3}\cmidrule(lr){4-5}
		& I & II & I & II \\
		\midrule
		Range (DN)   & $\le 123.8$ & $>123.8$ & $\le 133.7$ & $>133.7$ \\
		Fraction     & 73.8\%      & 26.2\%   & 46.8\%      & 53.2\%   \\
		$r_{\rm SSN}$ & $-0.56$    & $+0.52$  & $-0.59$     & $+0.65$  \\
		Phase        & anti & in & anti & in \\
		\bottomrule
	\end{tabular}
\end{table}

\subsection{Association with the magnetic populations}

We downloaded GONG synoptic magnetograms for the same period as the
171\,\AA\ synoptic maps and analyzed these data in a manner similar to
that of \citet{Chen2026a}. We found that, with a threshold of 2.2~G at
low latitudes and 2.1~G at high latitudes, the magnetic elements can be
divided into two parts: the low-value magnetic field (Low~B) is in
antiphase with the activity cycle at low latitudes and in phase at high
latitudes, whereas the high-value magnetic field (High~B) is exactly
out of phase with Low~B at both low and high latitudes---that is, its
phase relative to the activity cycle is opposite to that of Low~B.
These results are fully consistent with those of \citet{Chen2026a}.

\begin{figure*}[t]
	\centering
	\includegraphics[width=\textwidth]{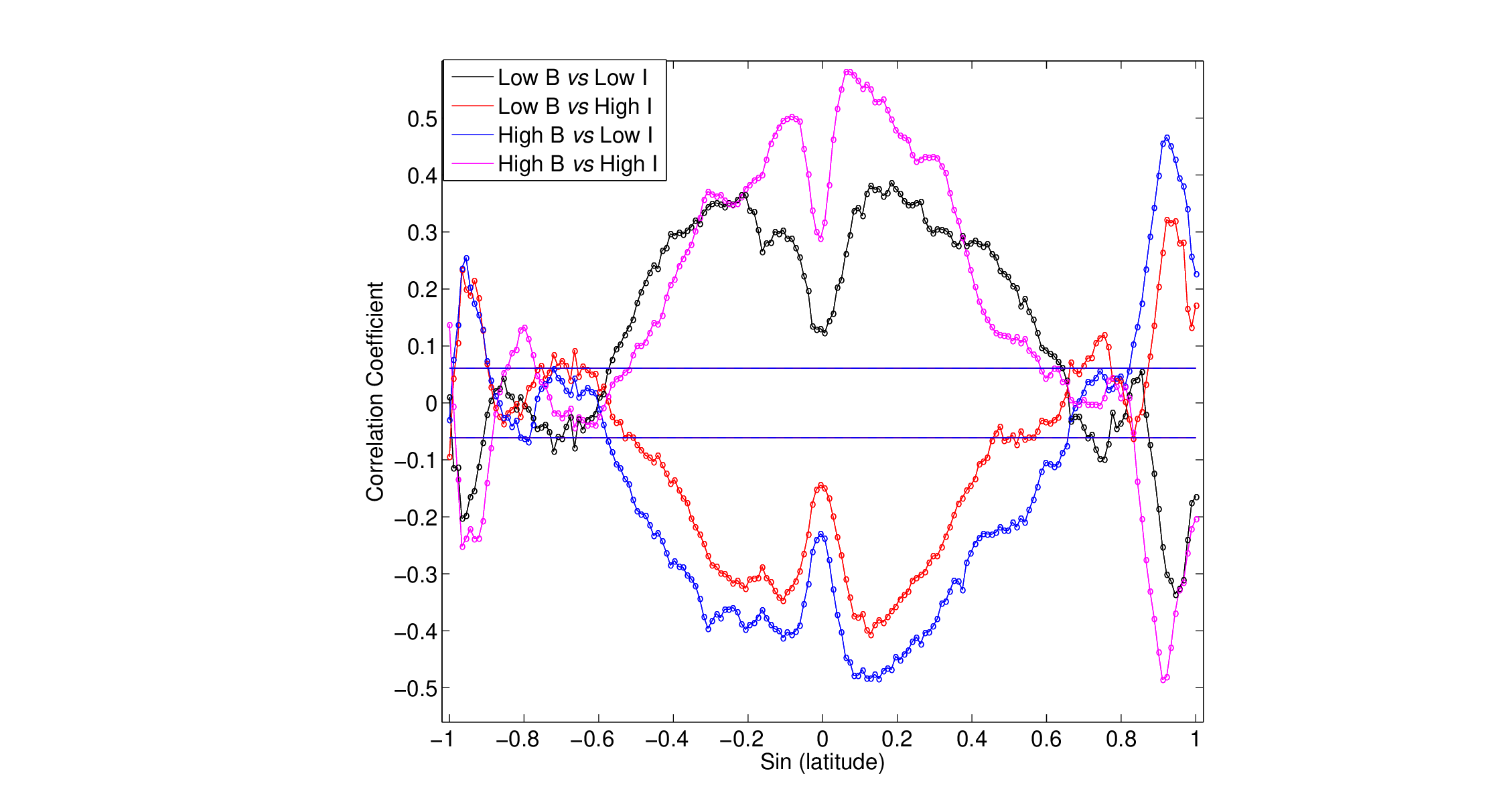}
	\caption{Correlation, at each of the 180 latitudes,
	between the time series of the two magnetic-field components (Low~B
	and High~B) and the time series of the two 171\,\AA\ components
	(Low~I and High~I). Black: Low~B vs.\ Low~I; red: Low~B vs.\
	High~I; blue: High~B vs.\ Low~I; magenta: High~B vs.\ High~I. The
	two horizontal lines mark the 95\% confidence levels. Over the bulk
	of the latitude range the correlations exceed the 95\% confidence
	level with the expected signs.}
	\label{fig:spatial}
\end{figure*}

We then computed, at each of the 180  latitudes, the
correlation between the time series of the two magnetic components
(Low~B and High~B) and the time series of the two 171\,\AA\ components
(Low~I and High~I, i.e.\ Components~I and~II); the result is shown in
Figure~\ref{fig:spatial}. The two families of curves are approximately
mirror images of each other: the in-phase combinations (Low~B--Low~I,
black; High~B--High~I, magenta) are significantly positive wherever the anti-phase
combinations (Low~B--High~I, red; High~B--Low~I, blue) are significantly negative,
and vice versa. Over the low-to-mid latitude range
($0 \lesssim |\sin(\mathrm{lat})| \lesssim 0.6$), the in-phase
correlations lie above the 95\% confidence level, reaching maxima of
$\approx 0.39$ (Low~B--Low~I) and $\approx 0.58$ (High~B--High~I),
while the anti-phase correlations lie below it, reaching minima of
$\approx -0.48$ (High~B--Low~I) and $\approx -0.41$
(Low~B--High~I). 
The correlations undergo a transitional change in sign within the mid-latitude range
($0.6 \lesssim  |\sin(\mathrm{lat})| \lesssim 0.8$),
and near the polar edges
($|\sin(\mathrm{lat})| \gtrsim 0.80$), 
the correlations have reversed sign relative to low latitudes.
Over the bulk of the latitude range, therefore, the magnetic
field and the coronal intensity are positively correlated when they are
in phase and negatively correlated when they are in anti-phase; that
is, the magnetic field enhances the intensity of the component with
which it shares its phase. 
Because the correlation varies systematically with latitude, we report it as a function of latitude.

The phase relations in Table~\ref{tab:components} acquire physical
meaning when combined with the magnetic populations that contribute to
the corona. Open network fields vary in anti-phase with the cycle, while
active regions and ephemeral regions vary in phase \citep{Chen2026b}.
At high latitudes, the weak-field group, corresponding to intranetwork
fields, accounts for 52.3\% of magnetic elements and varies in phase
with the cycle \citep{Chen2026a}.

At high latitudes, the closed structures are dominated by the
intranetwork population, whose strong tilt and dominant horizontal
component \citep{Jin2015,Gupta2014} are consistent with low-lying
closed loops. A much smaller contribution comes from the narrow
polarity inversion line, where ephemeral-region fields provide the
opposite-polarity footpoints required for closed loops, which are
otherwise absent in the single-polarity polar region \citep{Chen2026b}.
The intranetwork population is therefore the main closed-field
reservoir at high latitudes, while the inversion-line contribution is
numerically minor. Outside the inversion line, the polar region is
dominated by a single polarity and therefore by open flux. This open
character is not inferred from geometry alone: the fast solar wind,
which originates in open-field regions, is observed predominantly at
high latitudes during solar minimum \citep{McComas2000}. High-speed
streams are far more common in declining and minimum years than near
maximum, consistent with the polar open field expanding at minimum and
contracting at maximum. The polar open field is therefore supported by
both the field geometry and the in situ solar-wind observations.

At low latitudes, active regions and ephemeral regions are closed
loops. Network fields are in anti-phase with the cycle at both low and
high latitudes. At high latitudes, this anti-phase network population
is predominantly open, as indicated by the single-polarity polar
geometry and by the solar-wind connection. By analogy with the
high-latitude case, the low-latitude network fields are tentatively
associated with the open population. This association is less direct
than at high latitudes, because the low-latitude network fields are
spatially intermingled with active-region and ephemeral-region fields,
so closed and open structures coexist on unresolved scales and the
open/closed partition of an individual network element cannot be
determined from its phase behaviour alone. A point-by-point test
against co-temporal HMI magnetograms and against open/closed field maps
from PFSS or MHD models is left for future work. We note that such a
test cannot be carried out with the synoptic products used here: field
extrapolation requires full-disk magnetograms at individual times, and
a meaningful brightness comparison requires daily full-disk
171\,\AA\ images, so a rigorous test would require a separate data set.
Moreover, a single magnetogram--image pair would provide only one
snapshot and thus would not constitute statistical evidence.

We note that the phase reversal is a property of the time series of
each intensity component, not of the point-by-point spatial correlation
between field strength and brightness; point by point, stronger fields
still coincide with brighter emission \citep{Fisher1998}.

\subsection{Closed versus open topology, and the role of loop size}

\begin{figure*}[t]
	\centering
	\includegraphics[width=\textwidth]{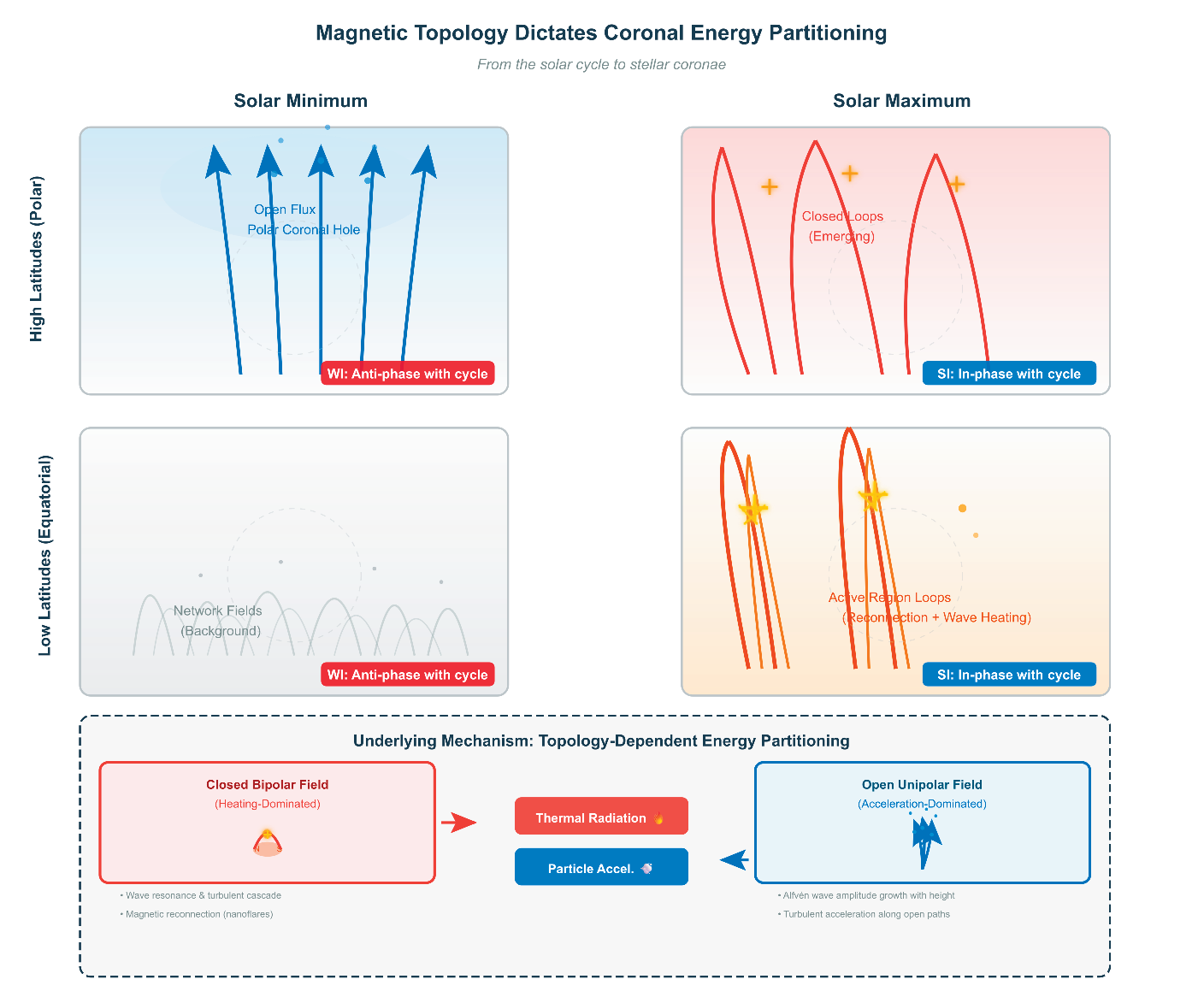}
	\caption{Schematic illustration of topology-dependent energy partitioning. Left: closed bipolar fields confine plasma and wave energy, converting magnetic energy primarily into thermal radiation. Right: open unipolar fields allow plasma to escape, with Alfv\'en-wave growth and turbulent acceleration generating outflow. In this framework, flux in a closed configuration is preferentially radiated, whereas flux in an open configuration is preferentially channeled into the wind. The figure is illustrative; a quantitative test against coronal field models is left for future work.}
	\label{fig:topology}
\end{figure*}

The magnetic populations identified above differ not only in phase but
in geometry. High-latitude intranetwork fields are strongly tilted and
possess a dominant horizontal component \citep{Jin2015,Gupta2014}; such
geometry cannot support field lines extending into the heliosphere, so
the fields must form low-lying closed loops. Energy deposited in these
loops is dissipated locally and radiated away. The stronger, more
vertical network fields, by contrast, are open; they radiate weakly but
channel their energy into the fast solar wind. It is the magnetic
topology---closed versus open---that governs whether deposited energy
becomes radiation or wind (Figure~\ref{fig:topology}).

The two populations also differ in size and footpoint geometry. High
latitudes are dominated by small, low-lying loops rooted in the tilted,
mixed-polarity intranetwork fields; low latitudes are dominated by
large, high closed loops rooted in active-region fields, with footpoint
inclinations closer to the radial direction. A tilted footpoint
displaced by convective motions would be expected to produce a larger shear component in
the injected Poynting flux than a radial footpoint does. This geometry
would tend to enhance dissipation at high latitudes, but we note it as
a possible contribution rather than a demonstrated effect; the primary
observational signature of this Letter is the sign reversal across the
intensity threshold, which holds at both latitudes.

The interpretation does not require specifying the microphysical
channel---reconnection or wave turbulence---because the observed
signature depends primarily on the geometry of the injection process
and on the population statistics of the emitting loops. We therefore
treat the heating channel as an open question.

\subsection{Connections to the solar wind}

The anti-phase component, which traces open network fields, implies
that open-field regions expand at solar minimum and contract at solar
maximum, consistent with the dominance of high-speed streams at
minimum.

\section{Discussion}

Our analysis shows that the solar-cycle duality seen in photospheric
magnetic fields \citep{Chen2026a} propagates into the corona. Coronal
intensity splits into a component in phase with the cycle and a
component in anti-phase, at both low and high latitudes. Combined
with the geometry of high-latitude magnetic elements, this leads to a
central inference: \emph{it is magnetic topology, rather than flux
	strength alone, that governs whether magnetic energy is confined and
	radiated or escapes as wind.}

The key observation is the phase reversal across the intensity
threshold, at both latitudes. The phase reversal cannot be explained by
variations in injection rate alone: it requires a confinement
mechanism. We identify closed magnetic topology as the mechanism
responsible, while noting that a direct co-registration with
open/closed field maps is needed to put this identification on a firmer
quantitative basis.

It is important to note that point-by-point comparisons between 3D field extrapolations and 171 \AA\ observations are subject to severe biases. First, static magnetic topology only provides the \emph{necessary condition} for heating; it does not determine \emph{when} the heating is triggered. The actual emission is dictated by time-dependent dynamic processes, which a static map cannot capture. Second, while advanced non-potential extrapolations (e.g., NLFFF) can include currents, they require high-quality vector magnetogram boundaries. Applying such models to long-term synoptic maps would introduce overwhelming boundary errors. Finally, spatial mismatches---specifically the height sensitivity of the 171 \AA\ emission ($\sim 1.05$--$1.3~R_\odot$) and projection effects---further prevent accurate point-to-point mapping. Consequently, a localized test would yield highly unreliable results. Our long-term statistical analysis bypasses these temporal and spatial uncertainties, providing a more robust topological constraint.

This finding reframes the coronal heating problem. The standard
question---by what mechanism is magnetic energy converted into
heat?---is posed at a single point and a single time. Such events are
localized and intermittent, and the standard framework asks how each
event converts magnetic energy into thermal energy, and how impulsive
heating on unresolved strands maintains the corona beyond the cooling
time of individual loops \citep{Klimchuk2006}. But the corona is not a
single event: it is a steady-state phenomenon that persists over years
and solar cycles. A steady state requires not only that energy be
injected, but that it be retained. The question we address is therefore
complementary to the standard one: what allows the entire coronal layer
to remain hot over long timescales?

The answer we identify is magnetic topology. Closed field structures
provide a global, long-lived constraint: energy deposited by localized
events has no open channel along which to escape, and must instead be
dissipated locally and radiated away. Open field structures provide an
escape channel, and the energy deposited there is converted into bulk
outflow rather than retained. It is this topological partitioning that
determines whether locally injected energy accumulates into a steady
corona or is lost to the solar wind.

This perspective differs from the standard heating problem in three
respects. First, it is global rather than local: the relevant quantity
is the topology of the entire coronal field, not the details of an
individual reconnection event. Second, it is long-term rather than
instantaneous: the relevant timescale is the years-to-decades
persistence of the coronal brightness field. Third, it is about
confinement rather than conversion: the question is not how magnetic
energy becomes heat, but why the resulting heat remains in the corona.

The persistence of the coronal brightness field over 14 years reflects
not the indefinite lifetime of individual loops but the continuous
supply of magnetic flux by the dynamo and its reorganization into
closed topology by photospheric dynamics. Individual loops are
dissipated and reformed, but the statistical ensemble of closed loops
persists.

The same confinement logic predicts that, in stellar coronae, X-ray
luminosity and mass-loss rate should remain correlated at low activity
but decouple at high activity \citep{Wood2005,Vidotto2014}, a prediction
now testable with JWST transit spectroscopy of escaping hydrogen and
helium from exoplanet atmospheres \citep{Allart2025,Krishnamurthy2025}.

Future work should (i) co-register the strong- and weak-component maps
with open/closed field maps derived from PFSS or MHD models, in
particular to constrain the open/closed partition of the low-latitude
network fields, which the present data do not establish directly; (ii)
combine the coronal-intensity components with in situ solar-wind
measurements to quantify the link between open-field contraction and
the solar-cycle modulation of high-speed streams; and (iii) extend the
analysis to transition-region lines to test whether the phase reversal
persists in the layer below the corona.

\section*{Appendix: Supplementary Methods}
\setcounter{figure}{0}
\renewcommand{\thefigure}{A\arabic{figure}}

\subsection*{A1. Data sources}

We used synoptic 171\,\AA\ maps from AIA/SDO \citep{Lemen2012}. The maps cover CRs 2097--2280, corresponding to 20 May 2010 through 14 February 2024. Maps were obtained from the NASA SDO synoptic archive (\url{https://sdo.gsfc.nasa.gov/data/synoptic/}). The original maps have a resolution of $1080$ latitudes $\times$ $3600$ longitudes. We binned each map by $10\times10$ to a resolution of $180$ latitudes $\times$ $360$ longitudes. One Carrington rotation (CR 2180) was missing from the archive; we filled it with the average of CRs 2179 and 2181. This affects one rotation out of 184 and does not influence any of the reported correlations.

Pseudo-radial photospheric magnetic field maps for the same Carrington
rotations as the synoptic 171\,\AA\ maps were obtained from the GONG
synoptic archive (\url{https://gong.nso.edu/data/magmap/})
\citep{Harvey1996}. These were used for the magnetic-population
analysis and the latitude-dependent correlation with the 171\,\AA\
intensity in Section~2.2 (Figure~\ref{fig:spatial}).

Daily sunspot numbers (version 2) were obtained from SILSO, Royal Observatory of Belgium (\url{https://www.sidc.be/SILSO/datafiles}).

\subsection*{A2. Calibration of the 171\,\AA\ synoptic maps}

Inspection of the synoptic maps revealed a brightness excess between 2011.05 and 2012.47 (CRs 2106--2124). This excess is instrumental in origin and is not related to solar activity. It appears as a uniform brightening across all latitudes and is therefore not removed by the latitude binning.

We used the two latitude strips closest to the equator ($\pm0.32^\circ$) as a reference, because the solar-cycle varying amplitude is minimal at the equator. For each of three temporal segments (before, during, and after the excess), we iteratively computed $\mu \pm n\sigma$ for $n = 5, 4, \dots, 1$, excluding points outside $\mu \pm n\sigma$ at each step, and used the final converged mean as a calibration benchmark (relative to the data after the excess). The benchmark was subtracted from each latitude series segment-wise. 
This procedure removes the instrumental excess while preserving the solar-cycle signal at all other times, as verified by the consistency of Data I and Data II.

\begin{figure}[t]
	\centering
	\includegraphics[width=0.95\columnwidth]{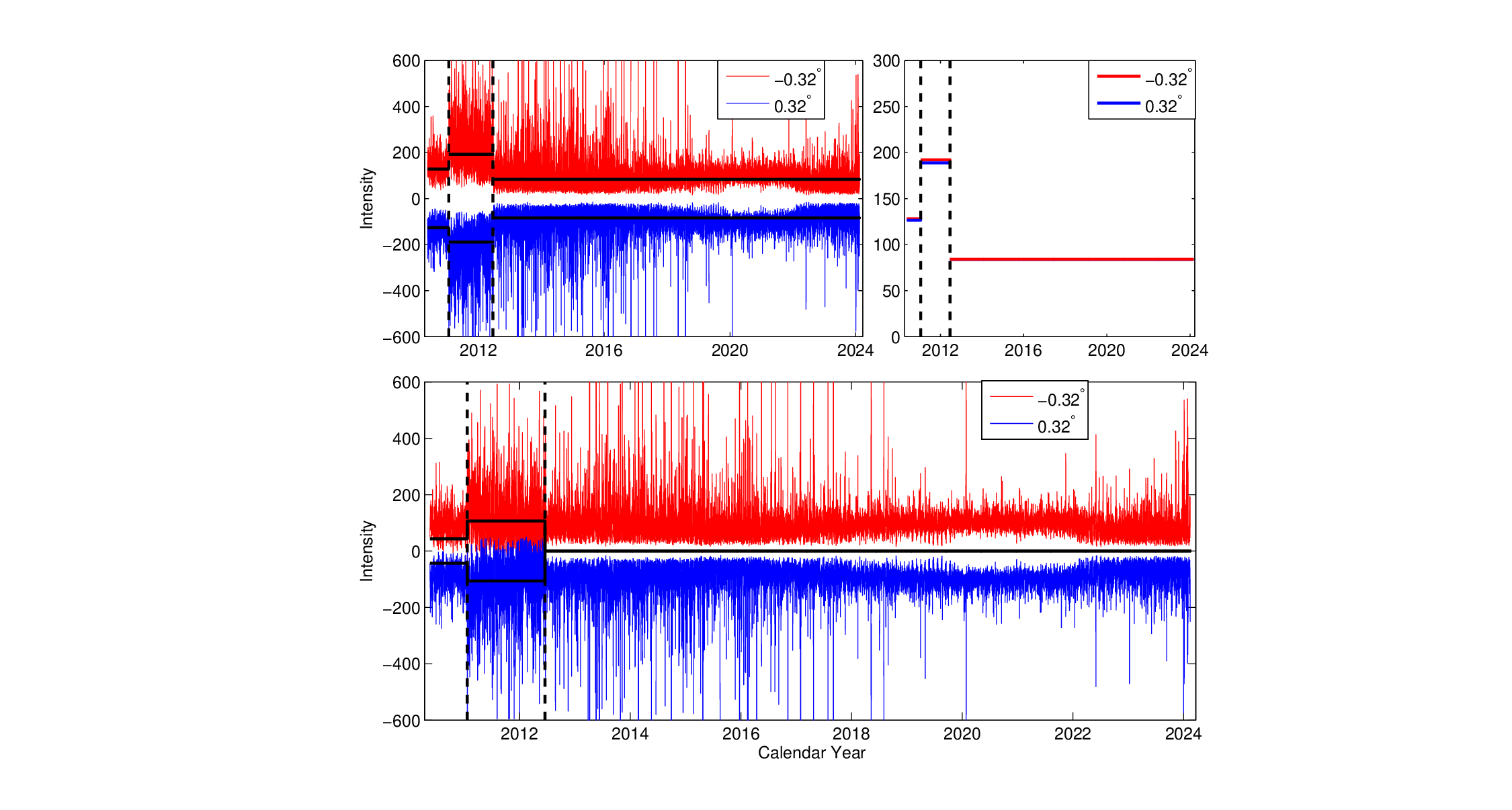}
	\caption{Calibration of the 171\,\AA\ brightness excess. Top left: intensity time series for the two equatorial latitude strips ($\pm0.32^\circ$); the $+0.32^\circ$ series is multiplied by $-1$ for display. The step-like excess between 2011.05 and 2012.47 is instrumental in origin. Top right: the calibration benchmark for each of the three temporal segments. Bottom: after segment-wise subtraction of the benchmark, the step is removed.}
	\label{fig:A1}
\end{figure}

Figure~\ref{fig:A1} shows the calibration procedure.

After calibration, two datasets were defined. Data~I is the full calibrated series, covering CRs 2097--2280 (2010 May 20 to 2024 February 14). Data~II is the post-calibration segment only, covering 2012.47--2024.02; this segment was left unchanged by the calibration procedure and therefore serves as a consistency check on the results.

\subsection*{A3. Correlation analysis}

For low latitudes ($0$--$55^\circ$), the 0--300 DN range was divided into 30 equal bins; values above 300 DN were capped at 300 DN. For high latitudes ($>55^\circ$), the 0--350 DN range was divided into 40 equal bins; values above 350 DN were capped at 350 DN. For each intensity bin, we formed two daily time series: the total intensity in that bin and the number of data points in that bin. The second series serves as a check on the first.

For each daily time series, we computed the Pearson correlation coefficient with the daily sunspot number (version 2, SILSO). The threshold is the intensity at which the correlation coefficient crosses zero, obtained by linear interpolation between adjacent bins. The qualitative result is robust to the choice of bin width: we repeated the analysis with 20, 30, and 40 bins for low latitudes, and with 30, 40, and 50 bins for high latitudes. The sign change persists in all cases, with thresholds varying by only a few DN.

\subsection*{A4. Phase structure of Data II}

Table~\ref{tab:A1} gives the phase structure of Data~II, obtained with the same binning and correlation procedure as Data~I. The thresholds, fractions, and correlation coefficients are consistent with those of Data~I, confirming that the two-component structure is not an artefact of the calibration.

\begin{table}[t]
	\centering
	\caption{Solar-cycle behaviour of the two coronal intensity components (Data~II). Component~I (below threshold) is anti-phase; Component~II (above threshold) is in-phase.}
	\label{tab:A1}
	\footnotesize
	\begin{tabular}{lcccc}
		\toprule
		& \multicolumn{2}{c}{Low} & \multicolumn{2}{c}{High} \\
		\cmidrule(lr){2-3}\cmidrule(lr){4-5}
		& I & II & I & II \\
		\midrule
		Range (DN)   & $\le 123.8$ & $>123.8$ & $\le 133.7$ & $>133.7$ \\
		Fraction     & 77.4\%      & 22.6\%   & 49.6\%      & 50.4\%   \\
		$r_{\rm SSN}$ & $-0.66$    & $+0.58$  & $-0.61$     & $+0.67$  \\
		Phase        & anti & in & anti & in \\
		\bottomrule
	\end{tabular}
\end{table}

\acknowledgments
The authors are grateful to the anonymous referee for a careful reading and for useful comments that helped us improve the manuscript, especially in clarifying the central observational result and tightening the interpretation.
This work is supported by the National Natural Science Foundation of China (12373059, 12373061), the Yunling-Scholar Project, the Yunnan Revitalization Talent Support Program Innovation Team Project (202405AS350012), and the specialized research fund for state key laboratories. The GONG synoptic magnetograms used in this work were acquired by instruments operated by NISP/NSO/AURA/NSF with contributions from NOAA.

\end{document}